\documentclass[10pt,letterpaper]{article}
\newif\ifChinese
\Chinesefalse
\def\Variant{3}
\newcommand{\PrimaryTitle}{Lim-PO: Replacing Reinforcement Learning with Fine-Tuning for Generative Recommendation}
\newcommand{\AuthorName}{Ziyun Huang}
\newcommand{\AuthorAffiliation}{Fudan University}
\usepackage{limpo-layout}
\begin{document}
\Opening
\thispagestyle{empty}
\section{Introduction}

Recommender systems have increasingly adopted conditional generation as a unified modeling framework. By representing items as discrete semantic identifiers (Semantic IDs, or SIDs), a generative recommender predicts a target item token by token from the user's history, bringing item representation, user modeling, and candidate generation into a common sequence modeling framework. TIGER demonstrated the potential of SID-based generative retrieval for sequential recommendation~\citep{rajput2023tiger}, and OneRec further integrated retrieval, ranking, and preference alignment into an end-to-end generative framework~\citep{deng2025onerec}. The continued development of open models, training data, and evaluation resources provides a foundation for directly optimizing user preferences and recommendation outcomes~\citep{zhou2025openonerec}.

Reinforcement learning has been introduced to align these models with objectives such as hit rate, coverage, and user feedback. GRPO constructs advantages through within-group reward comparisons, enabling policy optimization without a separately trained value network~\citep{shao2024deepseekmath}. However, sparse rewards and prefix dependencies in the SID space substantially affect this process. Once an early token directs generation into an unproductive branch, the model may rarely reach the target item within a finite rollout budget; identical rewards within a group produce zero reward advantages. On Amazon, we apply GRPO to a 300M-parameter model after SFT. Even with 32 rollouts per user, the probability of obtaining at least one nonzero reward at initialization is only 5.51\%.\footnote{We use 1,024 training users from each of Beauty, Sports, and Toys. For each user $u$, let $p_u$ be the target SID probability under the SFT checkpoint. We average $1-(1-p_u)^{32}$ over users.} To address this sparsity, \mbox{ReCast} introduces a positive example when every rollout in a group misses the target. It then contrasts the highest-reward positive with the negative whose structure most closely matches a target~\citep{zhang2026recast}. HRPO estimates SID prefix utilities from interactions within user cohorts and assigns credit to each token through the change in utility from one prefix to the next~\citep{guo2026hrpo}. \mbox{OxygenREC} uses an online ranking model to score generated items and supplies these scores as ranking rewards for policy updates across recommendation scenarios~\citep{zhang2026oxygenrec}.

We examine the structure supplied by recommendation data itself. In the no-thinking setting, the model directly generates fixed-length item SIDs. For verifiable rewards defined by observed interactions, the items receiving positive rewards and their complete SIDs are already present in the training data. Given user context $u$, these trajectories form an enumerable set $Y_u$, with zero reward assigned to the remaining trajectories under this reward definition. Their probabilities and log-probability gradients can therefore be computed directly through teacher forcing.

Building on this observation, we show that in a common generative recommendation setting, the population limits of reinforcement learning algorithms satisfying certain conditions can be expressed as supervised fine-tuning weighted by policy probabilities. GRPO is a prominent example. We therefore introduce a family of algorithms called Lim-PO. At each step, Lim-PO computes weights for the nonzero reward terms under the current policy and applies a weighted supervised update to the corresponding SIDs. This formulation provides a common implementation for several optimization methods and yields a supervised fine-tuning procedure that, like standard reinforcement learning, updates the model according to its current policy without extensive rollouts.

On three Amazon datasets, we compare GRPO, RLOO, and HCGRec with their respective Lim variants. The Lim methods achieve higher overall means on all three test metrics and reach the same validation quality sooner in eight of nine comparisons.

\section{Related Work}
\label{sec:related-work}

\paragraph{Supervision and preference learning in generative recommendation.}
TIGER formulates next-item prediction as generation of a semantic identifier (SID). Given a user history, the model maximizes the conditional likelihood of the target item's code at each level~\citep{rajput2023tiger}. Interaction logs supply these targets directly. Preference learning adds supervision about the relative quality of candidates. S-DPO compares one preferred item with several negatives in a single loss, giving greater gradient weight to negatives with higher implicit rewards~\citep{chen2024sdpo}. OneRec learns preferences over entire recommendation lists by using a reward model to compare candidate lists and iteratively updating the generator~\citep{deng2025onerec}.

\paragraph{Policy optimization with sparse feedback.}
GRPO and RLOO sample from the current policy and use rewards from the same group of trajectories to estimate an update~\citep{shao2024deepseekmath,ahmadian2024rloo}. With an item-hit reward, a group that misses the target on every draw has zero reward variation. HCGRec makes difficult targets easier to reach by supplying part of the target SID, supervising the hinted tokens, and applying GRPO to the sampled suffix~\citep{zhang2026hcgrec}. HRPO estimates the utility of SID prefixes from logged interactions within user cohorts and credits each token with the change in utility when it extends a prefix~\citep{guo2026hrpo}. GenRec's GRPO-SR obtains dense feedback from a reward model and gates that reward on relevance~\citep{zou2026genrec}. These approaches change where sampling starts, how credit is assigned, or how candidates are rewarded. Each still generates candidates for the update.

\section{Background}
\label{sec:background}
\label{sec:rec-structure}

In this section, we discuss the data characteristics of the post-training stage in mainstream generative recommendation. Building on these characteristics, we prove in Section~\ref{sec:limpo-limit} that for no-thinking generative recommendation models, the updates of certain reinforcement learning algorithms, including GRPO, converge as the number of rollouts tends to infinity to those of a supervised fine-tuning method whose weights depend on the current policy. We call this method Lim-PO. Since more rollouts are generally considered preferable when cost is disregarded, we boldly claim that these reinforcement learning methods are all strictly inferior to our proposed method and can be replaced at very low cost.

In the following discussion, we consider language models operating in no-thinking mode.

We adopt the formulation of OneRec~\citep{deng2025onerec} to formalize generative recommendation: the input consists of a user's interaction history $\mathcal H_u=(v_1^h,\ldots,v_n^h)$, and the output is a sequence of recommended items $\mathcal S=(v_1,\ldots,v_m)$. A multilevel quantization codebook encodes item $v$ as $\operatorname{SID}(v)=(c_1(v),\ldots,c_L(v))$, and the model autoregressively generates these discrete tokens from the user's history.

In this setting, we observe the following properties of generative recommendation data:

\subsubsection*{Property 1: SID paths as verifiable rewards}
Consider verifiable rewards defined by observed interactions. With a fixed item encoding, each target item in the training data directly supplies a complete SID trajectory. Let $\Omega_u$ denote the generation space and $Y_u\subseteq\Omega_u$ the known set of all nonzero-reward trajectories. The reward can then be written as
\begin{equation}
\begin{aligned}
r_u(y)&=\sum_{z\in Y_u}r_{u,z}\,\mathbf1\{y=z\},\\
&\qquad r_{u,z}\in\mathbb R\setminus\{0\}.
\end{aligned}
\label{eq:known-reward-support}
\end{equation}
In large language model tasks, multiple paths can lead to the same outcome and receive a reward. In generative recommendation, rewards are assigned directly to specified items reached through fixed SID paths. We therefore naturally expect the model to be able to obtain rewards in the offline setting without generating its own rollouts for exploration.

\subsubsection*{Property 2: fixed trajectory length}
With a fixed $L$-level SID encoding and direct generation of a single item, every rollout contains exactly $L$ actions. This gives most credit assignment methods, under both outcome supervision and process supervision, a useful mathematical property that supports our theory.

\section{Method}
\label{sec:limpo-limit}

\subsection{Lim-GRPO: Weighted Supervised Fine-Tuning}
\label{sec:lim-grpo}

This data structure makes expected rewards and their gradients directly computable from known trajectories in generative recommendation. Lim-GRPO uses this property for weighted supervised fine-tuning. For each known nonzero-reward path $y\in Y_u$ of user $u$, we use teacher forcing to score each SID token under the current policy given its observed prefix. The product of these conditional probabilities gives the path probability $p_{u,y}=p_\theta(y\mid u)$. The population moments of a general real-valued reward are
\begin{align}
\mu_u&=\sum_{y\in Y_u}p_{u,y}r_{u,y},\notag\\
\sigma_u^2&=\sum_{y\in Y_u}p_{u,y}r_{u,y}^2-\mu_u^2.
\label{eq:reward-moments}
\end{align}
For $\epsilon>0$, define the policy weight $w_{\theta,u}(y)=p_{u,y}r_{u,y}/(\sigma_u+\epsilon)$ and the weighted supervised objective anchored at the current parameters:
\begin{equation}
\begin{split}
\mathcal L_{\mathrm{Lim}}(\vartheta;\theta,u)
={}&-\frac1L\sum_{y\in Y_u}\sg[w_{\theta,u}(y)]\\
&\hspace{2em}\log p_\vartheta(y\mid u).
\end{split}
\label{eq:limpo-surrogate}
\end{equation}
Here $\sg$ denotes stop-gradient, $\vartheta$ is the optimization variable, and $\theta$ determines the weights for the current update. Nonnegative rewards yield nonnegative weighted cross-entropy; signed rewards yield a weighted log-likelihood objective with correspondingly signed coefficients.

At each update, we average Equation~\eqref{eq:limpo-surrogate} over a batch of users and take one optimizer step using the gradient at $\vartheta=\theta$. After the update, Lim-GRPO recomputes $p_{u,y}$, $\sigma_u$, and the weights under the new policy. This procedure scores the known SID paths directly without generating rollouts.

\subsection{The Infinite-Rollout Limit of GRPO}
\label{sec:grpo-population-limit}
\label{sec:lim-po}

Intuitively, when rollout cost is disregarded, more rollouts are generally expected to reduce the noise of a single update. We therefore conduct our theoretical analysis in the regime of sufficiently many rollouts. We now prove that a single GRPO parameter update approaches Lim-GRPO as the number of rollouts tends to infinity. We consider this sufficient to establish that Lim-GRPO is strictly superior to GRPO in effectiveness.

We consider a fixed user $u$ and the current policy $\pi_\theta$, and first specify the setting in which our theory holds:

\begin{assumption}[Fixed trajectories and verifiable rewards]
\label{ass:trajectory}
$\Omega_u$ is a finite, parameter-independent space of trajectories, each of length $L$. In an open neighborhood of $\theta$, $p_\vartheta(y\mid u)$ is positive, continuously differentiable, and normalized over $\Omega_u$. The reward $r_u:\Omega_u\to\mathbb R$ is parameter-independent, and its complete nonzero support $Y_u$ and associated values are known. Trajectories $y_1,y_2,\ldots$ are i.i.d.\ draws from $p_\theta(\cdot\mid u)$.
\end{assumption}

We consider GRPO~\citep{shao2024deepseekmath} without KL regularization or clipping. For $G$ trajectories sampled from the current policy, let $r_i=r_u(y_i)$, and let $\bar r_G$ and $\widehat\sigma_G$ denote the group reward mean and standard deviation, using $G$ as the denominator in the variance. Let $s_\theta(y)=\nabla_\theta\log p_\theta(y\mid u)$ denote the trajectory score vector. For $\epsilon>0$, the reward gradient for a single on-policy update is
\begin{equation}
\widehat g_G(u;\theta)
=\frac1{LG}\sum_{i=1}^{G}
\underbrace{\frac{r_i-\bar r_G}{\widehat\sigma_G+\epsilon}}_{\widehat A_i}
\,s_\theta(y_i).
\label{eq:finite-grpo}
\end{equation}

\begin{theorem}[The limit of GRPO]
\label{thm:grpo-limit}
Under Assumption~\ref{ass:trajectory}, as $G\to\infty$, the on-policy reward gradient in Equation~\eqref{eq:finite-grpo} converges almost surely and in mean square to
\begin{align}
g_\infty(u;\theta)
&=\frac1{L(\sigma_u+\epsilon)}
\sum_{y\in Y_u}p_{u,y}r_{u,y}s_\theta(y)\notag\\
&=-\left.\nabla_\vartheta\mathcal L_{\mathrm{Lim}}(\vartheta;\theta,u)
\right|_{\vartheta=\theta}.
\label{eq:limit}
\end{align}
Specifically, as $G\to\infty$,
\begin{equation}
\widehat g_G\xrightarrow{\mathrm{a.s.}}g_\infty,
\qquad
\E\|\widehat g_G-g_\infty\|_2^2\longrightarrow0.
\label{eq:limit-convergence}
\end{equation}
\end{theorem}

\paragraph{Proof sketch.}
Probability normalization gives $\E[s_\theta(y)]=0$. Decomposing the group update separates the empirical reward--score product from the product of the empirical reward mean and mean score. The strong law of large numbers eliminates the latter and converts the former into an enumerable reward-weighted gradient. Uniform boundedness of the update vectors then gives mean-square convergence. Differentiating Equation~\eqref{eq:limpo-surrogate} with its weights frozen recovers the same population update. The complete proof appears in Appendix~\ref{app:grpo-proof}.

\paragraph{Extension to Lim-PO.}
Appendix~\ref{app:affine-proof} gives the limiting forms of further reinforcement learning methods. We refer to Lim-GRPO and the corresponding weighted fine-tuning methods collectively as Lim-PO. Lim-PO achieves the theoretical limiting updates of multiple reinforcement learning algorithms with relatively little computation.

Finally, the following result holds for algorithms satisfying these conditions:

\begin{theorem}[A unified form with path and token weights]
\label{thm:token-limit}
Fix a user, a finite space of fixed-length trajectories defined by a fixed generation tree, and a positive, continuously differentiable policy normalized at every prefix. Write $v_{y,t}=\nabla_\theta\log\pi_\theta(y_t\mid u,y_{<t})$. Suppose a single update has the form
\begin{equation}
\widehat g_N=\sum_{y,t}\widehat w_{N,y,t}v_{y,t},
\label{eq:token-empirical}
\end{equation}
where coefficients are frozen during differentiation, uniformly bounded, and converge almost surely to computable deterministic weights $w_{y,t}$ as sample size increases or candidate coverage becomes complete. Then $\widehat g_N$ converges almost surely and in mean square to
\begin{equation}
\begin{aligned}
g_\infty&=\sum_{y,t}w_{y,t}v_{y,t}\\
&=-\left.\nabla_\vartheta\mathcal L_{\mathrm{token}}(\vartheta;\theta)\right|_{\vartheta=\theta},
\end{aligned}
\label{eq:token-limit}
\end{equation}
\begin{equation}
\begin{split}
\mathcal L_{\mathrm{token}}(\vartheta;\theta)
={}&-\sum_{y,t}\sg[w_{y,t}]\\
&\hspace{2em}\log\pi_\vartheta(y_t\mid u,y_{<t}).
\end{split}
\label{eq:token-loss}
\end{equation}
In particular, for token rewards under current-policy sampling, let
\begin{align}
G_t(y)&=\sum_{k=t}^{L}r_k(y_{\le k}),\notag\\
A_t(y)&=\frac{G_t(y)-b_t(y_{<t})-m_t}{s_t+\epsilon}.
\label{eq:token-return}
\end{align}
If rewards are fixed for the update, $b_t$ is a bounded prefix function, $m_t$ and $s_t\ge0$ are trajectory-independent population statistics, and $\epsilon>0$, equivalent weights are
\begin{equation}
w_{y,t}=\frac{p_\theta(y\mid u)G_t(y)}{s_t+\epsilon}.
\label{eq:token-return-weight}
\end{equation}
Token-averaged objectives additionally multiply these weights by $1/L$.
\end{theorem}

Hierarchical rewards and token-level credit assignment refine a path weight into a weight for each path and token. Appendix~\ref{app:affine-proof} provides the unified proof and method-specific substitutions. These algorithms include GRPO~\citep{shao2024deepseekmath}, RLOO~\citep{ahmadian2024rloo}, S-DPO~\citep{chen2024sdpo}, and HCGRec~\citep{zhang2026hcgrec}, as well as any other method satisfying the conditions above. Our subsequent experiments will build on these algorithms.

\section{Experiments}
\label{sec:experiments}

\subsection{Experimental Setup}

We built and trained a 303M-parameter T5-style encoder--decoder recommender~\citep{raffel2020t5} on Amazon.

Using the public four-level SID codebook, we initialized a separate model for each of Beauty, Sports, and Toys and obtained the initial checkpoints through standard supervised fine-tuning. We also trained OneRec-1.7B~\citep{zhou2025openonerec} on RecIF. The Amazon and RecIF experiments evaluate the method on a machine learning model and a language model, respectively. Appendix~\ref{app:recif} reports the full RecIF experiments.

We paired GRPO, RLOO, and HCGRec with their respective Lim variants. All six methods used a constant learning rate of $1.6\times10^{-5}$ and one A800 GPU per run.

\subsection{Recommendation Quality}
\label{sec:amazon}

Table~\ref{tab:amazon-results} reports test results on the three Amazon datasets. Averaging equally across datasets and method pairs, the Lim variants improve Hit@1 by 6.9\%, Recall@5 by 7.7\%, and NDCG@5 by 8.0\% relative to the original methods. Lim-GRPO achieves the highest Recall@5 and NDCG@5 on every dataset. Overall, the Lim methods perform better.

\noindent\begin{minipage}{\linewidth}
\captionof{table}{Amazon test (\%)}
\label{tab:amazon-results}
\centering
\small
\newcommand{\AmazonMethod}{Method}
\newcommand{\AmazonOriginal}{Original methods}
\newcommand{\AmazonLim}{Lim-PO methods}
\fontsize{8.3}{10.2}\selectfont
\providecommand{\AmazonEntry}[3]{#1 & #2 & #3}
\newcommand{\AmazonMetrics}{{Hit@1} & {Recall@5} & {NDCG@5}}
\setlength{\tabcolsep}{1.5pt}
\renewcommand{\arraystretch}{1.10}
\begin{tabular*}{\textwidth}{@{\extracolsep{\fill}}l*{4}{rrr}@{}}
\toprule
 & \multicolumn{3}{c}{\textbf{Beauty}} & \multicolumn{3}{c}{\textbf{Sports}} & \multicolumn{3}{c}{\textbf{Toys}} & \multicolumn{3}{c}{\textbf{Mean}} \\
\cmidrule(lr){2-4}\cmidrule(lr){5-7}\cmidrule(lr){8-10}\cmidrule(l){11-13}
\AmazonMethod & \AmazonMetrics & \AmazonMetrics & \AmazonMetrics & \AmazonMetrics \\
\midrule
\multicolumn{13}{@{}l}{\itshape \AmazonOriginal} \\
GRPO & \AmazonEntry{0.4606}{2.2403}{1.3490} & \AmazonEntry{0.3764}{1.2585}{0.8070} & \AmazonEntry{0.5048}{1.8751}{1.1675} & \AmazonEntry{0.4473}{1.7913}{1.1078} \\
RLOO & \AmazonEntry{0.4427}{2.1017}{1.2610} & \AmazonEntry{0.3736}{0.8456}{0.5945} & \AmazonEntry{0.4945}{1.8545}{1.1647} & \AmazonEntry{0.4370}{1.6006}{1.0067} \\
HCGRec & \AmazonEntry{0.4695}{2.2716}{1.3644} & \AmazonEntry{0.4129}{1.5422}{0.9695} & \AmazonEntry{0.4636}{1.9833}{1.2157} & \AmazonEntry{0.4487}{1.9324}{1.1832} \\
\midrule
\multicolumn{13}{@{}l}{\itshape \AmazonLim} \\
Lim-GRPO & \AmazonEntry{\textbf{0.5098}}{\textbf{2.5712}}{\textbf{1.5335}} & \AmazonEntry{\textbf{0.5815}}{\textbf{1.9355}}{\textbf{1.2726}} & \AmazonEntry{0.5564}{\textbf{2.0863}}{\textbf{1.3109}} & \AmazonEntry{\textbf{0.5492}}{\textbf{2.1977}}{\textbf{1.3723}} \\
Lim-RLOO & \AmazonEntry{0.3711}{2.1017}{1.2178} & \AmazonEntry{0.3736}{1.0647}{0.7141} & \AmazonEntry{\textbf{0.5770}}{1.7051}{1.1415} & \AmazonEntry{0.4406}{1.6238}{1.0245} \\
Lim-HCGRec & \AmazonEntry{0.4561}{2.3208}{1.3744} & \AmazonEntry{0.3652}{1.3933}{0.8691} & \AmazonEntry{0.4842}{2.0194}{1.2488} & \AmazonEntry{0.4352}{1.9112}{1.1641} \\
\bottomrule
\end{tabular*}

\end{minipage}\par

\subsection{Lim-PO Is Substantially Faster than Reinforcement Learning}
\label{sec:amazon-efficiency}

We compare the time each pair of methods takes to reach the same validation Expected Hit@1. For each pair, the target is the lower of the two observed peak scores. Following MLPerf Training~\citep{mattson2020mlperf}, we round validation scores down to 0.001 percentage points and take the fastest first crossing across three configurations per method, including validation.

Table~\ref{tab:amazon-time} reports the target score and time to target for each pair. Figure~\ref{fig:amazon-speedup} shows a geometric mean speedup of $1.54\times$ for the Lim variants across the nine pairs.

\noindent\begin{minipage}{\linewidth}
\begin{minipage}[c]{.51\linewidth}\captionof{table}{Time to target}
\label{tab:amazon-time}
\centering
\small
\newcommand{\TimeHeaders}{Method & Target (\%) & Original (s) & Lim (s) & Speedup}
\setlength{\tabcolsep}{2pt}
\begin{tabular*}{\linewidth}{@{\extracolsep{\fill}}lrrrr@{}}
\toprule
\TimeHeaders \\
\midrule
\multicolumn{5}{@{}l}{\itshape Beauty} \\
GRPO & 0.292 & \textbf{404.2} & 590.7 & 0.68$\times$ \\
RLOO & 0.372 & 621.4 & \textbf{311.2} & 2.00$\times$ \\
HCGRec & 0.218 & 869.5 & \textbf{558.9} & 1.56$\times$ \\
\addlinespace[2pt]
\multicolumn{5}{@{}l}{\itshape Sports} \\
GRPO & 0.275 & 1245.0 & \textbf{1057.2} & 1.18$\times$ \\
RLOO & 0.268 & 1151.7 & \textbf{497.8} & 2.31$\times$ \\
HCGRec & 0.070 & 219.1 & \textbf{94.0} & 2.33$\times$ \\
\addlinespace[2pt]
\multicolumn{5}{@{}l}{\itshape Toys} \\
GRPO & 0.444 & 930.4 & \textbf{651.6} & 1.43$\times$ \\
RLOO & 0.423 & 868.2 & \textbf{651.5} & 1.33$\times$ \\
HCGRec & 0.339 & 465.3 & \textbf{249.1} & 1.87$\times$ \\
\bottomrule
\end{tabular*}
\end{minipage}\hfill
\begin{minipage}[c]{.46\linewidth}
\centering
\includegraphics[width=\linewidth]{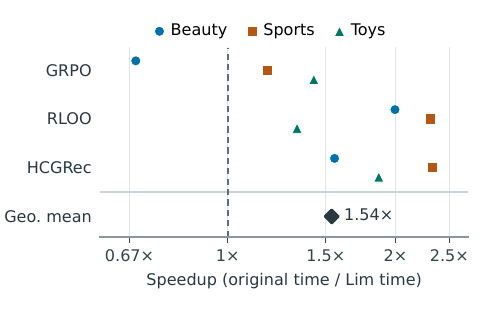}
\captionof{figure}{Paired speedups}
\label{fig:amazon-speedup}\end{minipage}\end{minipage}\par

\par\medskip\noindent\begin{minipage}{\linewidth}
The curves in Figure~\ref{fig:optimizer-time} show that the efficiency gain comes primarily from spending less time per update. Across the nine pairs in Table~\ref{tab:amazon-time}, the original-to-Lim ratios through the target checkpoint have geometric means of $1.54\times$ for training time per update and $1.002\times$ for the update count.
\par\smallskip
\centering
\includegraphics[width=.68\linewidth]{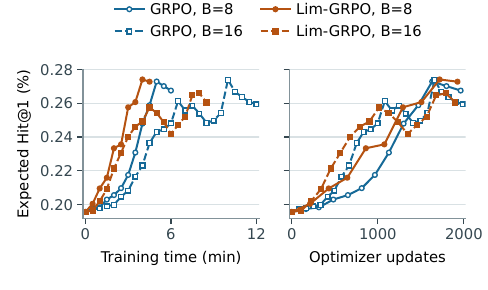}
\captionof{figure}{Beauty curves}
\label{fig:optimizer-time}\end{minipage}\par

\section{Conclusions}

We introduced Lim-PO for generative recommendation with naturally sparse feedback and a known set of rewarding paths. Our analysis derives weighted fine-tuning updates for methods such as GRPO and RLOO and establishes their population-gradient and estimation-error properties. Across our experiments, Lim-PO improves both recommendation quality and training efficiency over its underlying algorithms. Weighted fine-tuning thus lets a generative recommender compute the corresponding limiting updates directly from known reward paths, avoiding the cost of sampling rollouts.

\bibliographystyle{icml2027}
\bibliography{references}
\clearpage

\appendix
\section{Complete Proofs}
\label{app:proofs}

This appendix proves Theorem~\ref{thm:grpo-limit}, gives the unified proof of Theorem~\ref{thm:token-limit} and its method-specific substitutions in Appendix~\ref{app:affine-proof}, and proves Proposition~\ref{prop:strict-mse}. For fixed $u,\theta$, abbreviate $p_y=p_\theta(y\mid u)$, $r_y=r_u(y)$, and $s_y=\nabla_\theta\log p_\theta(y\mid u)$, and suppress the user subscript on $\mu_u,\sigma_u$. The GRPO and RLOO results use i.i.d.\ current-policy trajectories; the extensions specify their own candidate and sampling distributions.

\subsection{The Score Identity}
\label{app:score}

\begin{lemma}[Baseline cancellation]
\label{lem:score}
Under Assumption~\ref{ass:trajectory}, $\E[s_y]=0$. For any finite, trajectory-independent scalar $b$,
\begin{equation}
\E[(r_y-b)s_y]=\E[r_ys_y]=\sum_{y\in Y_u}p_yr_ys_y=\nabla_\theta\mu.
\label{eq:score-identity}
\end{equation}
\end{lemma}
\begin{proof}
Differentiation commutes with summation over a finite space, so
\begin{equation}
\E[s_y]=\sum_{y\in\Omega_u}p_y\nabla_\theta\log p_y
=\sum_{y\in\Omega_u}\nabla_\theta p_y
=\nabla_\theta\sum_{y\in\Omega_u}p_y
=\nabla_\theta1=0.
\end{equation}
Substituting $b\E[s_y]=0$ eliminates the baseline. Since rewards vanish outside $Y_u$ and are parameter-independent,
$\E[r_ys_y]=\sum_{y\in Y_u}r_y\nabla_\theta p_y=\nabla_\theta\mu$.
\end{proof}

\subsection{Proof of Theorem~\ref{thm:grpo-limit}}
\label{app:grpo-proof}

\begin{proof}
We establish the limit of the empirical update, mean-square convergence, and the gradient identity for the supervised objective in sequence.

\textbf{Step 1: Decompose the empirical update.}
Equation~\eqref{eq:finite-grpo} averages the per-trajectory gradients $\widehat A_i s_{y_i}/L$ over the group. Define
\begin{equation}
\bar s_G=\frac1G\sum_{i=1}^G s_{y_i},\qquad
\bar h_G=\frac1G\sum_{i=1}^G r_{y_i}s_{y_i},\qquad
\bar v_G=\frac1G\sum_{i=1}^G r_{y_i}^2.
\end{equation}
Substituting the group advantages into Equation~\eqref{eq:finite-grpo} gives the exact decomposition
\begin{equation}
\widehat g_G=\frac{\bar h_G-\bar r_G\bar s_G}{L(\widehat\sigma_G+\epsilon)},
\qquad \widehat\sigma_G^2=\bar v_G-\bar r_G^2.
\label{eq:grpo-decomposition}
\end{equation}

\textbf{Step 2: Identify the almost-sure limit.}
Rewards and score vectors are bounded on the finite trajectory space. Applying the strong law of large numbers componentwise and invoking Lemma~\ref{lem:score} yields
\begin{equation}
(\bar r_G,\bar v_G,\bar s_G,\bar h_G)
\xrightarrow{\mathrm{a.s.}}
\left(\mu,\E[r_y^2],0,\sum_{y\in Y_u}p_yr_ys_y\right).
\end{equation}
Consequently, $\widehat\sigma_G\to\sigma$ almost surely. Since $\widehat\sigma_G+\epsilon\ge\epsilon>0$, the continuous mapping theorem applied to Equation~\eqref{eq:grpo-decomposition} gives
\begin{equation}
\widehat g_G\xrightarrow{\mathrm{a.s.}}
\frac{\sum_{y\in Y_u}p_yr_ys_y}{L(\sigma+\epsilon)}=g_\infty.
\end{equation}

\textbf{Step 3: Establish mean-square convergence.}
Let $M=\max_{y\in\Omega_u}\|s_y\|_2<\infty$. The triangle and Cauchy--Schwarz inequalities imply
\begin{align}
\|\widehat g_G\|_2
&\le\frac{M}{L(\widehat\sigma_G+\epsilon)}
\frac1G\sum_{i=1}^G|r_{y_i}-\bar r_G|\notag\\
&\le\frac{M}{L(\widehat\sigma_G+\epsilon)}
\left[\frac1G\sum_{i=1}^G(r_{y_i}-\bar r_G)^2\right]^{1/2}
=\frac{M\widehat\sigma_G}{L(\widehat\sigma_G+\epsilon)}\le\frac ML.
\label{eq:uniform-bound}
\end{align}
The almost-sure limit also satisfies $\|g_\infty\|_2\le M/L$, and hence
$\|\widehat g_G-g_\infty\|_2^2\le4M^2/L^2$. Combining Step 2 with dominated convergence establishes
$\E\|\widehat g_G-g_\infty\|_2^2\to0$.

\textbf{Step 4: Construct the equivalent supervised update.}
The weights in Equation~\eqref{eq:limpo-surrogate} remain fixed when differentiating with respect to $\vartheta$. Therefore,
\begin{equation}
\begin{aligned}
-\left.\nabla_\vartheta\mathcal L_{\mathrm{Lim}}(\vartheta;\theta,u)\right|_{\vartheta=\theta}
&=\frac1L\sum_{y\in Y_u}\frac{p_yr_y}{\sigma+\epsilon}
\left.\nabla_\vartheta\log p_\vartheta(y\mid u)\right|_{\vartheta=\theta}
\\
&=\frac{\sum_{y\in Y_u}p_yr_ys_y}{L(\sigma+\epsilon)}
=g_\infty.
\end{aligned}
\end{equation}
Together, these four steps establish the theorem.
\end{proof}

\subsection{Unified Proof and Extensions to Other Optimization Methods}
\label{app:affine-proof}

We preserve each method's objective and derive its deterministic path weights. Throughout this subsection, the trajectory space is finite and parameter-independent, and path probabilities are positive and continuously differentiable in a neighborhood of the update parameters. We omit clipping and additional KL penalties. We evaluate GRPO and RLOO at the policy that generated the trajectories. S-DPO uses a fixed reference policy and negative sampling distribution. HCGRec retains the explicit ratios to a fixed old policy throughout the update. Reference policies and sampling distributions are held fixed during differentiation. Each method retains its original normalization: token-averaged updates include $1/L$, while sequence-level preference losses use sequence log probabilities.

\subsubsection{Unified Token-Level Proof}
\label{app:token-proof}

\begin{proof}[Proof of Theorem~\ref{thm:token-limit}]
\leavevmode\par
\textbf{Step 1: Pass to the deterministic update.}
At fixed $u,\theta$, the finite set of token score vectors $v_{y,t}$ has a maximum norm $M_{\mathrm{tok}}$. If $|\widehat w_{N,y,t}|\le B$ for all indices and all $N$, coefficientwise convergence gives
\begin{equation}
\|\widehat g_N-g_\infty\|_2
\le M_{\mathrm{tok}}\sum_{y,t}|\widehat w_{N,y,t}-w_{y,t}|
\xrightarrow{\mathrm{a.s.}}0.
\end{equation}
The squared difference is bounded by $(2B|\Omega_u|LM_{\mathrm{tok}})^2$, so dominated convergence also gives mean-square convergence. Differentiating the frozen-weight loss in Equation~\eqref{eq:token-loss} gives the same vector. For a fully enumerated candidate set, the finite sum itself is the deterministic update.

\textbf{Step 2: Cancel prefix baselines.}
Let $\mathcal A(h)$ be the fixed set of allowed next tokens at prefix $h$. Conditional normalization implies
\begin{equation}
\begin{aligned}
\E[v_{y,t}\mid y_{<t}=h]
&=\sum_{a\in\mathcal A(h)}\pi_\theta(a\mid u,h)\nabla_\theta\log\pi_\theta(a\mid u,h)\\
&=\nabla_\theta1=0.
\end{aligned}
\label{eq:prefix-score}
\end{equation}
Thus $\E[B_t(y_{<t})v_{y,t}]=0$ for every bounded prefix function $B_t$. Applying this identity to $B_t=(b_t+m_t)/(s_t+\epsilon)$ in Equation~\eqref{eq:token-return} gives
\begin{equation}
\E\!\left[\sum_t A_t(y)v_{y,t}\right]
=\sum_{y,t}\frac{p_yG_t(y)}{s_t+\epsilon}v_{y,t}.
\label{eq:prefix-cancelled-update}
\end{equation}
Past rewards are also prefix-measurable: for $k<t$, $\E[r_k(y_{\le k})v_{y,t}]=0$. This establishes reward-to-go credit assignment for additive rewards. The same cancellation holds for prefix-dependent normalizers bounded away from zero, by conditioning on that prefix.

\textbf{Step 3: Establish the sampling conditions.}
For i.i.d.\ $y_i\sim p_\theta$, write $\widehat p_N(y)=N^{-1}\sum_i\mathbf1\{y_i=y\}$. With bounded returns and fixed prefix baselines, empirical per-position means and standard deviations converge to their population values by the strong law. Hence
\begin{equation}
\begin{aligned}
\widehat w_{N,y,t}
&=\widehat p_N(y)\frac{G_t(y)-b_t(y_{<t})-\widehat m_{N,t}}{\widehat s_{N,t}+\epsilon}\\
&\xrightarrow{\mathrm{a.s.}}
p_y\frac{G_t(y)-b_t(y_{<t})-m_t}{s_t+\epsilon}.
\end{aligned}
\label{eq:token-empirical-weights}
\end{equation}
Finite returns, bounded baselines, and the positive denominator bound supply the uniform coefficient bound used in Step 1. Step 2 then replaces these limiting coefficients by the gradient-equivalent weights in Equation~\eqref{eq:token-return-weight}. A finite mixture of fixed contexts, including hints or user cohorts, follows by applying the argument conditionally and summing with the context probabilities.
\end{proof}

\paragraph{Single-update clipping and KL terms.}
At the candidate-generating parameters, every likelihood ratio is one and lies inside the clipping interval, so the clipped and unclipped reward gradients coincide. A population KL penalty to the current sampling policy has zero gradient at that point. For a fixed positive reference $q$, a forward-KL penalty $\beta_{\mathrm{KL}}\sum_y p_y\log(p_y/q_y)$ contributes the additional ascent weights
\begin{equation}
\begin{aligned}
w_y^{\mathrm{KL}}&=-\beta_{\mathrm{KL}}p_y\log\frac{p_y}{q_y},\\
-\beta_{\mathrm{KL}}\nabla_\theta D_{\mathrm{KL}}(p_\theta\|q)
&=\sum_y w_y^{\mathrm{KL}}s_y.
\end{aligned}
\label{eq:kl-path-weights}
\end{equation}
This follows by differentiating the KL and using $\sum_y p_ys_y=0$. Its frozen weights can be added to the reward weights.

\paragraph{Sequence-level specialization.}
For any finite weights $w_y(\theta)$, define
\begin{equation}
g(\theta)=\sum_y w_y(\theta)s_y,\qquad
\mathcal L_w(\vartheta;\theta)
=-\sum_y\sg[w_y(\theta)]\log p_\vartheta(y\mid u).
\label{eq:extension-surrogate}
\end{equation}
Since $s_y=\sum_t v_{y,t}$, Equation~\eqref{eq:extension-surrogate} is the specialization of Theorem~\ref{thm:token-limit} with the same coefficient at every token. The weights are recomputed at each update and held fixed during backpropagation. Below, we identify the coefficients and sampling limits for each method using this common proof.

\subsubsection{Affine Advantages for GRPO and RLOO}
\label{app:affine-advantages}

\begin{corollary}[A unified supervised form for affine advantages]
\label{cor:affine}
Under the trajectory, policy, and reward conditions of Assumption~\ref{ass:trajectory}, consider a population advantage $A_u(y)=a_u r_u(y)+b_u$, where $a_u,b_u$ are finite, trajectory-independent scalars. Then
\begin{equation}
\frac1L\E[A_u(y)s_\theta(y)]
=\frac1L\sum_{y\in Y_u}a_up_{u,y}r_{u,y}s_\theta(y).
\label{eq:affine-limit}
\end{equation}
A supervised objective with frozen weights $a_up_{u,y}r_{u,y}$ implements this update exactly. The population limit of RLOO has $a_u=1$; GRPO has $a_u=(\sigma_u+\epsilon)^{-1}$.
\end{corollary}

\paragraph{Coefficient identification.}
Lemma~\ref{lem:score} gives
\begin{equation}
\frac1L\E[(a_ur_y+b_u)s_y]
=\frac{a_u}{L}\E[r_ys_y]+\frac{b_u}{L}\E[s_y]
=\frac1L\sum_{y\in Y_u}a_up_yr_ys_y.
\end{equation}
Replacing the weights in Equation~\eqref{eq:limpo-surrogate} by $a_up_yr_y$ and freezing them during the update recovers this vector.

\subsubsection{RLOO}
\label{app:rloo}

For RLOO~\citep{ahmadian2024rloo}, let $G>1$. The advantage of trajectory $i$ satisfies
\begin{equation}
\widehat A_i^{\mathrm{RLOO}}
=r_{y_i}-\frac1{G-1}\sum_{j\ne i}r_{y_j}
=\frac G{G-1}(r_{y_i}-\bar r_G).
\end{equation}
The finite-group update consequently obeys
\begin{equation}
\begin{aligned}
\widehat g_G^{\mathrm{RLOO}}
&=\frac1{LG}\sum_{i=1}^G\widehat A_i^{\mathrm{RLOO}}s_{y_i}
=\frac G{G-1}\frac{\bar h_G-\bar r_G\bar s_G}{L}\\
&\xrightarrow{\mathrm{a.s.}}
\frac1L\sum_{y\in Y_u}p_yr_ys_y.
\end{aligned}
\end{equation}
Writing $R=\max_y|r_y|$ and $M=\max_y\|s_y\|_2$, we have $\|\widehat g_G^{\mathrm{RLOO}}\|_2\le2RM/L$, so dominated convergence also gives mean-square convergence. Finally, the population advantage of GRPO is $(r_y-\mu)/(\sigma+\epsilon)$, corresponding to $a_u=(\sigma+\epsilon)^{-1}$ and $b_u=-\mu/(\sigma+\epsilon)$, which yields Equation~\eqref{eq:limit}.

The leave-one-out baseline is independent of trajectory $y_i$. Thus, for every $G>1$, its contribution has zero expectation by Lemma~\ref{lem:score}, giving the additional finite-group identity
\begin{equation}
\begin{aligned}
\E[\widehat g_G^{\mathrm{RLOO}}]
&=\frac1L\sum_{y\in Y_u}p_yr_ys_y
=-\left.\nabla_\vartheta\mathcal L_{\mathrm{Lim\text{-}RLOO}}(\vartheta;\theta)\right|_{\vartheta=\theta},
\\
\mathcal L_{\mathrm{Lim\text{-}RLOO}}(\vartheta;\theta)
&=-\frac1L\sum_{y\in Y_u}\sg[p_yr_y]\log p_\vartheta(y\mid u).
\end{aligned}
\label{eq:rloo-surrogate}
\end{equation}
Hence RLOO is unbiased at finite group size and converges almost surely and in mean square to the exact supervised update. For GRPO, Equation~\eqref{eq:limit} supplies weights $p_yr_y/[L(\sigma+\epsilon)]$ for general real-valued rewards; both reward moments in Equation~\eqref{eq:reward-moments} use the known nonzero support. These RLOO and GRPO constructions require $O(|Y_u|L)$ trajectory-token evaluations for single-item tasks. Listwise tasks can further exploit the reward's combinatorial structure; Section~\ref{sec:experiments} gives the Recall@32 construction.

\subsubsection{S-DPO: Tilted Negative Weights}
\label{app:sdpo}

Let $q_y>0$ be a fixed reference policy and write $h_y=\log(p_y/q_y)$, so that $\nabla_\theta h_y=s_y$. For one positive and $K$ negatives, S-DPO~\citep{chen2024sdpo} has the per-example loss
\begin{equation}
\mathcal L_K=-h_++\log\left(e^{h_+}+\sum_{j=1}^K e^{h_{z_j}}\right).
\label{eq:sdpo-finite}
\end{equation}

Suppose $(z_1,\ldots,z_K)\sim\nu^{\otimes K}$, where $\nu$ is fixed during the update. Define
\begin{equation}
Z=\sum_z\nu_z e^{h_z},\qquad
\widetilde\nu_z=\frac{\nu_z e^{h_z}}{Z}
=\frac{\nu_z p_z/q_z}{\sum_a\nu_a p_a/q_a}.
\label{eq:sdpo-tilt}
\end{equation}
Then $\mathcal L_K-\log K\to\mathcal L_\infty=-h_++\log Z$ almost surely, and
\begin{equation}
\begin{gathered}
-\nabla_\theta\mathcal L_K\longrightarrow
g_{\mathrm{S\text{-}DPO},\infty}
=s_+-\sum_z\widetilde\nu_zs_z
\\[-0.2ex]
\text{almost surely and in mean square}.
\end{gathered}
\label{eq:sdpo-limit}
\end{equation}
The associated supervised objective is
\begin{equation}
\mathcal L_{\mathrm{S\text{-}DPO}}^w(\vartheta;\theta)
=-\log p_\vartheta(y_+\mid u)
+\sum_z\sg[\widetilde\nu_z]\log p_\vartheta(z\mid u).
\label{eq:sdpo-loss}
\end{equation}

\paragraph{Coefficient identification.}
The strong law gives $K^{-1}\sum_j e^{h_{z_j}}\to Z>0$ and $K^{-1}\sum_j e^{h_{z_j}}s_{z_j}\to\sum_z\nu_z e^{h_z}s_z$. Differentiating the finite loss first gives
\begin{equation}
-\nabla_\theta\mathcal L_K
=s_+-\frac{K^{-1}e^{h_+}s_++K^{-1}\sum_j e^{h_{z_j}}s_{z_j}}
{K^{-1}e^{h_+}+K^{-1}\sum_j e^{h_{z_j}}}.
\end{equation}
Taking the ratio limit proves Equation~\eqref{eq:sdpo-limit}. With $M=\max_y\|s_y\|_2$, these gradients have norm at most $2M$, since the fraction is a convex combination of score vectors. Dominated convergence gives mean-square convergence. Differentiating Equation~\eqref{eq:sdpo-loss} with its weights frozen recovers the same vector.

\subsubsection{HCGRec}
\label{app:hcgrec}

Fix a user and the hint selected by the preprocessing of HCGRec~\citep{zhang2026hcgrec}. Let $x_h$ be the hinted context, $m=L-h>0$ the suffix length, and $s^\star$ the correct suffix. Retain the original binary exact-match reward $r(s)=\mathbf1\{s=s^\star\}$ and define
\begin{equation}
\begin{gathered}
q(s)=\pi_{\mathrm{old}}(s\mid x_h),\qquad p_\theta(s)=\pi_\theta(s\mid x_h),\qquad Q=q(s^\star),\\
\rho_t(s)=\frac{p_\theta(s_t\mid x_h,s_{<t})}{q(s_t\mid x_h,s_{<t})},\qquad D=\sqrt{Q(1-Q)}+\epsilon,\quad\epsilon>0.
\end{gathered}
\label{eq:hcgrec-notation}
\end{equation}
The old policy $q$ remains fixed during the update. Both policies are normalized on the same finite action space, with positive old-policy conditional probabilities throughout that space. New-policy probabilities are positive and continuously differentiable near the current parameters.

\paragraph{Population limit of the original loss.}
For independent suffixes $s_i\sim q$, the original unclipped suffix loss is
\begin{equation}
\mathcal L_G(\theta)=-\frac1{Gm}\sum_{i=1}^{G}
\frac{r(s_i)-\bar r_G}{\widehat\sigma_G+\epsilon}
\sum_{t=1}^{m}\rho_t(s_i).
\label{eq:hcgrec-finite}
\end{equation}
The strong law gives $\bar r_G\to Q$ and $\widehat\sigma_G\to\sqrt{Q(1-Q)}$. Thus, for each fixed new-policy parameter $\theta$,
\begin{equation}
\mathcal L_G(\theta)\xrightarrow{\mathrm{a.s.}}
\mathcal L_\infty(\theta)
=-\frac1{mD}\E_{s\sim q}\!\left[(r(s)-Q)\sum_{t=1}^{m}\rho_t(s)\right].
\label{eq:hcgrec-population}
\end{equation}
The reward term satisfies $\E_q[r(s)\sum_t\rho_t(s)]=Q\sum_t\rho_t(s^\star)$. Every new policy satisfying the support conditions obeys
\begin{equation}
\begin{aligned}
\E_q[\rho_t(s)]
&=\sum_{s_{<t}}q(s_{<t})\sum_a q(a\mid x_h,s_{<t})
\frac{p_\theta(a\mid x_h,s_{<t})}{q(a\mid x_h,s_{<t})}\\
&=\sum_{s_{<t}}q(s_{<t})\sum_a p_\theta(a\mid x_h,s_{<t})=1.
\end{aligned}
\label{eq:hcgrec-ratio-identity}
\end{equation}
The limit of the original suffix loss therefore has the explicit form
\begin{equation}
\boxed{\mathcal L_\infty(\theta)=-\frac{Q}{mD}\sum_{t=1}^{m}\rho_t(s^\star)+\frac QD.}
\label{eq:hcgrec-limit-loss}
\end{equation}
The term $Q/D$ is constant in the parameters being updated. Differentiating Equation~\eqref{eq:hcgrec-finite} first and taking the empirical-frequency limit on the finite space gives $\nabla_\theta\mathcal L_G\to\nabla_\theta\mathcal L_\infty$ almost surely. At fixed $\theta$, the ratios and their gradients are bounded on the finite space, and the denominator is at least $\epsilon$. Dominated convergence also gives mean-square convergence of the losses and gradients.

\paragraph{Token-weighted fine-tuning.}
Differentiating the limiting loss gives
\begin{equation}
\begin{gathered}
-\nabla_\theta\mathcal L_\infty
=\sum_{t=1}^{m}w_t(\theta)\nabla_\theta\log p_\theta(s_t^\star\mid x_h,s_{<t}^\star),\\
w_t(\theta)=\frac{Q\rho_t(s^\star)}{mD}.
\end{gathered}
\label{eq:hcgrec-weights}
\end{equation}
Retaining the original prefix supervision and its coefficient, Equation~\eqref{eq:token-loss} gives the supervised implementation
\begin{equation}
\begin{aligned}
\mathcal L_{\mathrm{HCGRec}}^w(\vartheta;\theta)
&=-\sum_{t=1}^{m}\sg[w_t(\theta)]\log p_\vartheta(s_t^\star\mid x_h,s_{<t}^\star)
+\lambda\mathcal L_{\mathrm{prefix}}^{\mathrm{SFT}}(\vartheta),\\
\mathcal L_{\mathrm{prefix}}^{\mathrm{SFT}}(\vartheta)
&=-\mathbf1\{h>0\}\sum_{t=1}^{h}\log\pi_\vartheta(y_t^\star\mid x,y_{<t}^\star).
\end{aligned}
\label{eq:hcgrec-loss}
\end{equation}
Differentiation at $\vartheta=\theta$ recovers the population update of the full original loss. When reusing old rollouts, hold $q,Q,D$ fixed and recompute $\rho_t$ and $w_t$ under the new policy. Equation~\eqref{eq:hcgrec-ratio-identity} sums the population contribution of zero-reward suffixes exactly. When $p_\theta=q$, the ratios equal one; writing $P=p_\theta(s^\star)$ reduces the weights to $w_t=P/[m(\sqrt{P(1-P)}+\epsilon)]$.

\subsection{Strict Estimation Error with Finite Rollouts}
\label{app:mse-proof}

\begin{proposition}[Strict estimation error with finite rollouts]
\label{prop:strict-mse}
Under Assumption~\ref{ass:trajectory}, let $\mathcal R_u=\{r_u(y):y\in\Omega_u\}$, and define the probability mass of reward value $c$ as
\begin{equation}
q_u(c)=\sum_{y\in\Omega_u:\,r_u(y)=c}p_{u,y}.
\label{eq:reward-mass}
\end{equation}
For every finite $G\ge1$,
\begin{equation}
\E\|\widehat g_G-g_\infty\|_2^2
\ge\left(\sum_{c\in\mathcal R_u}q_u(c)^G\right)
\|g_\infty\|_2^2.
\label{eq:strict-mse}
\end{equation}
This lower bound is strictly positive whenever $g_\infty\ne0$; exact summation in Lim-GRPO has zero corresponding error.
\end{proposition}

\begin{proof}
For each $c\in\mathcal R_u$, define $E_c=\{r_{y_1}=\cdots=r_{y_G}=c\}$. Independence gives
$\mathbb P(E_c)=q_u(c)^G$, and events corresponding to distinct reward values are disjoint. On $E_c$, we have $\bar r_G=c$ and $\widehat\sigma_G=0$, so every $\widehat A_i=0$ and hence $\widehat g_G=0$. Nonnegativity of the squared norm yields
\begin{align}
\E\|\widehat g_G-g_\infty\|_2^2
&\ge\sum_{c\in\mathcal R_u}
\E\!\left[\mathbf1_{E_c}\|\widehat g_G-g_\infty\|_2^2\right]\notag\\
&=\sum_{c\in\mathcal R_u}\mathbb P(E_c)\|g_\infty\|_2^2
=\left(\sum_{c\in\mathcal R_u}q_u(c)^G\right)\|g_\infty\|_2^2.
\end{align}
Since $\mathcal R_u$ is finite and $\sum_c q_u(c)=1$, we have $\sum_c q_u(c)^G>0$ for every finite $G$. The bound is therefore strictly positive whenever $g_\infty\ne0$. The supervised gradient in Theorem~\ref{thm:grpo-limit} equals $g_\infty$ by exact summation, so its corresponding mean-square error is zero.
\end{proof}

The gap follows from the event that all rewards in a group take the same value. This event has probability $\sum_c q_u(c)^G$ and makes every advantage, and hence the update, zero. Thus, for a fixed user and current policy, Lim-GRPO computes the population gradient exactly with finite computation and has strictly smaller mean-square error in estimating this gradient than any finite-group GRPO update.

\section{Supplementary Experiments on RecIF}
\label{app:recif}

We evaluate Lim-GRPO, GRPO, and ordinary supervised fine-tuning on RecIF, starting from the same OneRec-1.7B initialization. Our main comparisons fix the learning rate and independently search the number of users per update to characterize effectiveness and efficiency. We find that Lim-GRPO consistently outperforms GRPO and also delivers substantial improvements in efficiency. With two consecutive validation checks required to reach a common target, Lim-GRPO reaches 5\% Hit@1 in 210.1 seconds and 1.6\% Recall@32 in 90.3 seconds, yielding respective speedups of 1.57$\times$ and 7.65$\times$ over the fastest GRPO configurations.

\subsection{Experimental Setup}

We conduct our experiments on the RecIF dataset using the open-source OneRec-1.7B model. We hold the learning rate fixed and search the other hyperparameters to characterize the capabilities of the different algorithms.

All methods start from the same OpenOneRec model weights~\citep{zhou2025openonerec}. We freeze the base model and the SID codebook and train rank-8 LoRA adapters with scaling parameter 16 and dropout 0. Each user context contains at most 128 historical interactions, and the model directly generates SIDs of length $L=3$.

Lim-GRPO and GRPO share a learning rate of $1.6\times10^{-5}$. We search user batch sizes $\{4,8,16,32,64,128\}$ for GRPO and $\{1,2,4,8,16\}$ for Lim-GRPO. Ordinary SFT uses equally weighted positive-trajectory cross-entropy and a grid of three learning rates, $\{4\times10^{-6},1.6\times10^{-5},6.4\times10^{-5}\}$, and two user batch sizes, $\{4,16\}$. All methods use AdamW with $\beta=(0.9,0.999)$, $\epsilon_{\mathrm{Adam}}=10^{-8}$, weight decay 0.01, and a constant learning rate. Reward optimization uses one parameter update per batch. The coefficients for KL regularization, additional SFT anchoring, and gradient clipping are set to zero.

Each run uses one NVIDIA RTX PRO 6000 Blackwell Server Edition GPU. Training time includes rollout generation, forward and backward passes, and optimizer execution. Validation, model loading, and checkpoint saving are recorded separately. Validation occurs approximately every 30 seconds of accumulated training time. After at least 120 seconds of training, a run stops following four consecutive checks without an absolute improvement of $5\times10^{-5}$. All curves extend to their observed early-stopping points.

\subsection{Objectives and Evaluation Metrics}

Let $p_{u,y}=p_\theta(y\mid u)$, $n_u=|Y_u|$, and $P_u=\sum_{y\in Y_u}p_{u,y}$. We evaluate expected hit rate and coverage under independent sampling from the current policy:
\begin{align}
J_{\mathrm{Hit@1}}(u)&=P_u,\label{eq:hit}\\
J_{\mathrm{Recall@}K}(u)&=\frac1{n_u}\sum_{y\in Y_u}\bigl[1-(1-p_{u,y})^K\bigr],\label{eq:recall}
\end{align}
where $K=32$ and repeated occurrences of a positive item within a list count once. Reported scores average these quantities over validation users.

For Hit@1, GRPO samples $G=32$ SIDs per user and assigns a binary reward according to whether each SID matches a known positive. For Recall@32, each user receives $M=4$ sampled lists, each containing $K=32$ independently generated SIDs, and GRPO computes advantages across the four list rewards. The corresponding Lim-GRPO variants compute the population reward gradients for these two objectives.

Write $\sg$ for stop-gradient. For a batch of $B$ users, the Hit@1 Lim-GRPO loss is
\begin{equation}
\mathcal L_{\mathrm{Hit}}=-\frac1{LB}\sum_u\sum_{y\in Y_u}\sg\!\left[\frac{p_{u,y}}{\sqrt{P_u(1-P_u)}+\epsilon}\right]\log p_{u,y}.
\label{eq:hitloss}
\end{equation}
The corresponding Recall@32 loss is
\begin{equation}
\mathcal L_{\mathrm{Recall}}=-\frac1{LKB}\sum_u\sum_{y\in Y_u}\sg\!\left[\frac{Kp_{u,y}(1-p_{u,y})^{K-1}}{n_u(\sigma_{R,u}+\epsilon)}\right]\log p_{u,y},
\label{eq:recallloss}
\end{equation}
where $\epsilon=10^{-6}$ and $\sigma_{R,u}$ is the standard deviation of the Recall reward of a length-$K$ list under the current policy. We recompute all weights at the current parameters and stop their gradients in the weighted cross-entropy. The factors $1/L$ and $1/(LK)$ implement token averaging over a single SID and a complete list, respectively, matching the GRPO implementation.

The list-reward standard deviation can also be computed directly from positive-item probabilities. With $h_y=1-(1-p_{u,y})^K$,
\begin{align}
c_{yz}&=(1-p_{u,y}-p_{u,z})^K\notag\\
&\quad -(1-p_{u,y})^K(1-p_{u,z})^K,\\
\sigma_{R,u}^2&=\frac{\sum_y h_y(1-h_y)+2\sum_{y<z}c_{yz}}{n_u^2}.
\label{eq:variance}
\end{align}
Ordinary SFT uses
\begin{equation}
\mathcal L_{\mathrm{SFT}}=-\frac1{LB}\sum_u\frac1{n_u}\sum_{y\in Y_u}\log p_{u,y}.
\label{eq:sft}
\end{equation}

\subsection{Effectiveness per Update}

\begin{figure}[!htbp]
\centering
\includegraphics[width=0.94\linewidth]{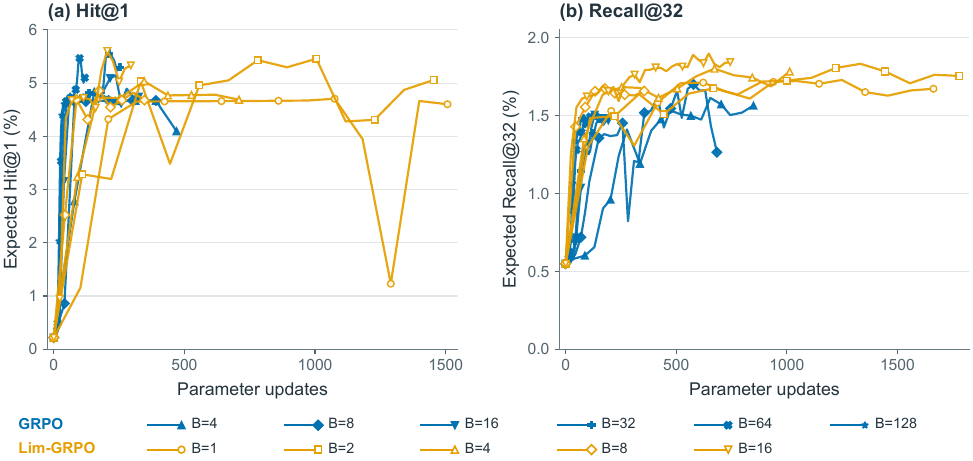}
\caption{RecIF by step}
\label{fig:steps}
\end{figure}

For Hit@1, Lim-GRPO and GRPO show similar early-stage improvement when progress is measured by individual parameter updates. This agrees with our theoretical characterization: at a shared learning rate, the reward gradient of a single GRPO update approaches that of Lim-GRPO as the number of rollouts grows. Figure~\ref{fig:steps} presents the parameter-update curves for every experimental configuration. At matched user batch sizes in the Hit@1 comparison, both methods rise rapidly during the early stage and subsequently occupy a similar score range. The complete Recall@32 curves further show how coverage grows and converges across configurations.

Theorem~\ref{thm:grpo-limit} establishes the population limit of these individual updates. Substituting $r_{u,y}=1$ and $\sigma_u^2=P_u(1-P_u)$ into Equation~\eqref{eq:limpo-surrogate} gives the experimental Hit@1 loss in Equation~\eqref{eq:hitloss}. For Recall@32, differentiating the analytic expectation in Equation~\eqref{eq:recall} gives the coefficient $Kp_{u,y}(1-p_{u,y})^{K-1}/n_u$. Multiplication by the complete-list token-averaging factor $1/(LK)$ and the population reward-normalization factor $(\sigma_{R,u}+\epsilon)^{-1}$ yields Equation~\eqref{eq:recallloss}.

\subsection{Reward Sparsity and Computational Efficiency}

\begin{figure}[!htbp]
\centering
\includegraphics[width=0.94\linewidth]{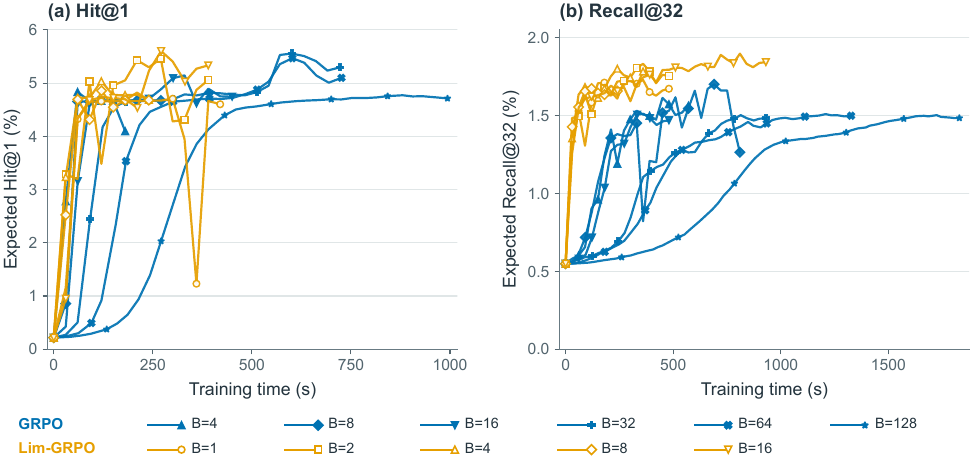}
\caption{RecIF by time}
\label{fig:efficiency}
\end{figure}

Figure~\ref{fig:efficiency} connects GRPO's training efficiency to the reachability of rewarding trajectories. Because rewards are sparse, at a fixed policy the expected number of rollouts needed to first reach a positive trajectory is $n_\theta(u)=1/P_u$, providing an informative reward signal for an update. For updates organized into single-user binary-reward groups, let $q_G(P_u)$ denote the probability that the group contains different rewards, and $T_G$ the number of rollouts consumed through the first such group. Then
\begin{align}
q_G(P_u)&=1-(1-P_u)^G-P_u^G,\label{eq:q}\\
\E[T_G]
&=\frac{G}{q_G(P_u)}\geq\frac1{P_u}=n_\theta(u).
\label{eq:waiting}
\end{align}

If each rollout incurs average computation time $c_{\mathrm{roll}}$, the rate of obtaining informative reward groups is bounded by
\begin{equation}
f_{\mathrm{GRPO}}(u)\leq\frac{q_G(P_u)}{G c_{\mathrm{roll}}}
\leq\frac{P_u}{c_{\mathrm{roll}}}.
\label{eq:rate}
\end{equation}
Here, an informative reward update is defined by a group with nonzero reward advantages; optimizer steps are recorded separately. Across the six Recall@32 GRPO runs, 3,024 out of 37,236 user presentations produced nonconstant list rewards, a proportion of 8.12\%. This quantifies the sparsity of informative reward signals in the observed training process.

Lim-GRPO allows the user batch size to control the accuracy--speed trade-off. For each user, it directly evaluates probabilities and gradients for the $x_u=|Y_u|$ known nonzero-reward trajectories. Let $c_{\mathrm{TF}}$ denote the teacher-forcing cost per trajectory. The cost of a single-user update can be written as
\begin{equation}
C_{\mathrm{Lim}}(u)=x_u c_{\mathrm{TF}}+c_{\mathrm{mom}}(x_u)+c_{\mathrm{opt}},
\label{eq:limcost}
\end{equation}
with update frequency $f_{\mathrm{Lim}}(u)=1/C_{\mathrm{Lim}}(u)$. Here, $c_{\mathrm{mom}}$ is the cost of computing reward moments: it grows linearly with $x_u$ for Hit@1, while the current Recall@32 implementation includes $O(x_u^2)$ positive-item pair terms. The term $c_{\mathrm{opt}}$ denotes optimizer cost. A batch of $B$ users contains $\sum_u x_u$ positive trajectories; computation can share user prefixes and batch trajectory evaluations. The positive-set size and user batch size thus directly determine the computation available for each update.

\subsection{Recommendation Quality and Time to Target}

Table~\ref{tab:best} reports the highest validation score obtained in each method's batch search and the training time at that checkpoint. Lim-GRPO obtains the highest score in both comparisons. Selecting checkpoints by the highest validation metric retains the initial model for all six ordinary SFT configurations, with initial Hit@1 and Recall@32 of 0.216\% and 0.549\%, respectively. These comparisons demonstrate the benefit of positive-trajectory weights derived from the current policy and the optimization target.

\begin{table}[!htbp]
\caption{Peak scores}
\label{tab:best}
\centering
\small
\begin{tabular*}{0.68\linewidth}{@{\extracolsep{\fill}}llrrr@{}}
\toprule
Objective & Method & $B$ & Score (\%) & Sec.\\
\midrule
Hit@1 & GRPO & 32 & 5.556 & 600.5\\
 & Lim-GRPO & 16 & \textbf{5.603} & 271.0\\
\addlinespace
Recall@32 & GRPO & 8 & 1.701 & 690.4\\
 & Lim-GRPO & 16 & \textbf{1.898} & 810.2\\
\bottomrule
\end{tabular*}
\end{table}

To compare the time required to achieve the same outcome, we define sustained attainment as reaching a target score at two consecutive validation checks and select the fastest batch configuration for each method. GRPO and Lim-GRPO require 330.2 and 210.1 seconds to reach 5\% Hit@1, respectively. For 1.6\% Recall@32, the corresponding times are 690.4 and 90.3 seconds, yielding speedups of 1.57$\times$ and 7.65$\times$. Time to target and peak-score checkpoints characterize training speed and achieved quality, respectively, while the user batch size provides a controllable computational setting for both.

\end{document}